\pdfoutput=1
\documentclass[11pt,letterpaper]{article}

\usepackage[T1]{fontenc}
\usepackage[utf8]{inputenc}
\usepackage{mathpazo}
\usepackage[scaled=0.92]{helvet}
\usepackage{microtype}
\usepackage[left=1.08in,right=1.08in,top=0.95in,bottom=1.0in]{geometry}
\usepackage{booktabs}
\usepackage{array}
\usepackage{float}
\usepackage{amssymb}
\usepackage{amsmath}
\usepackage{xcolor}
\usepackage{enumitem}
\usepackage{titlesec}
\usepackage{caption}
\usepackage[numbers,sort&compress]{natbib}
\usepackage[colorlinks=true,linkcolor=blue!50!black,citecolor=blue!50!black,urlcolor=blue!50!black]{hyperref}
\usepackage{pgfplots}
\usepgfplotslibrary{groupplots}
\pgfplotsset{compat=1.16}

\titleformat{\section}{\large\bfseries}{\thesection}{0.7em}{}
\titleformat{\subsection}{\normalsize\bfseries}{\thesubsection}{0.6em}{}
\titlespacing*{\section}{0pt}{1.15em plus 0.2em minus 0.1em}{0.45em}
\titlespacing*{\subsection}{0pt}{0.9em plus 0.15em minus 0.1em}{0.35em}

\setlist{topsep=4pt,itemsep=3pt,parsep=0pt}

\floatstyle{ruled}
\newfloat{algorithm}{tbp}{loa}
\floatname{algorithm}{Algorithm}

\begin{document}

\begin{center}
  \rule{\linewidth}{1.0pt}\\[0.65em]
  {\Large\bfseries Fast, Cheap, and Faithful:\\[0.15em]
  A Regional Sandbox for Autonomous RecSys Research\par}
  \vspace{0.55em}
  \rule{\linewidth}{0.5pt}\\[0.9em]
  {\normalsize
    Yi Wu$^1$, \;
    Klemen Kloboves$^2$, \;
    Ruixiao Sun$^1$, \;
    Daokun Jiang$^1$, \;
    Mengyu Fu$^1$, \\[0.25em]
    Yujie Zhou$^1$, \;
    Libo Wang$^1$, \;
    Yincheng Mao$^1$, \;
    Zhenrui Yue$^2$, \;
    Bhaswati Das Gupta$^1$, \\[0.25em]
    Sagar Savla$^2$, \;
    Xiaojie Dai$^2$, \;
    Liang Liu$^1$, \;
    Hong Yan$^2$
  }\\[0.6em]
  {\small\color{black!75}
    $^1$Google \qquad $^2$Google DeepMind
  }
\end{center}
\vspace{0.6em}

\begin{abstract}
\noindent
LLM agents can now implement new modeling ideas in hours, shifting the bottleneck in large-scale recommender systems from ideation to evaluation, where verifying a change in production still takes weeks to months. A common way to evaluate faster is to train on a random subsample of traffic, but random subsampling thins out the user--item interaction graph and degrades model quality. We instead propose the \emph{Regional Sandbox}: train the unchanged production architecture on all data from one small, self-contained region, preserving dense local interactions at a fraction of the cost. Evaluated on the ranking model of a major short-form video platform, the Regional Sandbox matches production quality in a live regional experiment, whereas an equal-size random-subsample model significantly degrades satisfied user engagement. It trains an order of magnitude faster in streaming mode---and nearly two orders of magnitude faster on a materialized snapshot---while producing an offline signal with lower run-to-run noise and higher directional agreement with production than random subsampling. We further propose a multi-evaluator agent framework that coordinates sandbox and production evaluations through a shared journal, enabling engineers and LLM agents to find changes later adopted in production.

\vspace{0.5em}
\end{abstract}

\section{Introduction}
With LLM agents, ideas for better recommender models are cheap to generate and implement. Evaluating them is not. On the ranking model of a major short-form video platform, one iteration usually takes weeks to months: an offline comparison alone takes several days of training, and a live A/B experiment takes days to weeks to prepare and longer to reach a verdict. Evaluation, not ideation, now limits how fast engineers and LLM agents improve the model.

A fast evaluation environment (a sandbox) must satisfy three requirements. It must be \emph{fast}, so that an engineer with an LLM agent can run many iterations per day. It must be \emph{cheap}, so that many variants can run at the same time. And it must be \emph{faithful}: a change that helps in the sandbox must also help the production model.

Two common ways to evaluate faster are a \emph{Small Model Sandbox}, which shrinks the model, and a \emph{Small Data Sandbox}, which trains the production model on a random subset of the data. A smaller model can change which ideas work, because many changes interact with model size. A random subset keeps the model, but it thins out the interaction graph: each user keeps only a fraction of the co-viewers and creators that the full model sees.

We propose the \emph{Regional Sandbox}: train the unchanged production architecture on \emph{all} the data of one region. The data of one region is a dense, self-contained interaction graph, because its users mostly watch content from the same region. The sandbox has two modes by design: an \emph{online} mode that trains on the data stream, so that its models can be served in live experiments, and an \emph{offline} mode that trains on a preprocessed snapshot of the region's data stored on disk, for fast offline evaluation. Evaluated on a major short-form video platform, we make four contributions:
\begin{enumerate}
\item \textbf{Fast and cheap.} On half the accelerator chips, the online mode trains about 10$\times$ faster than the production trainer on the same days of data, and the offline mode about 90$\times$ faster (\S\ref{sec:speed}).
\item \textbf{Faithful offline signal.} Compared on the same data dates, it has 40\% lower noise than an equal-size Small Data Sandbox and agrees with the direction of more production changes, 24 vs.\ 19 of 29 (\S\ref{sec:transfer}).
\item \textbf{Enables live-experiment iteration.} Unlike random subsampling of the same size (which reduces satisfied user engagement by about 5\%), the Regional Sandbox matches production in our regional live experiment, making it practical to iterate directly with cheap live experiments on regional traffic (\S\ref{sec:quality}).
\item \textbf{Multi-evaluator agent.} We propose a high-level framework coordinating multiple evaluators (sandbox and full-size, offline and online) via a shared journal, with findings verified in production (\S\ref{sec:framework}, \S\ref{sec:cases}).
\end{enumerate}

\section{Background and Related Work}\label{sec:bg}
\textbf{Industrial streaming recommenders and experimentation.} Production ranking models typically train continuously in chronological order on a live stream of user interactions (single-pass online training~\cite{liu2022monolith}). Alongside the accelerators, a pool of CPU-based data preprocessing workers reads raw interaction logs, parses examples, runs feature transformations and vocabulary lookups, and streams batches to the accelerators, while checkpoints are exported to serving so the model tracks new items and shifting user interests. Two evaluation stages dominate iteration time:
\begin{itemize}
\item \emph{Offline evaluation:} branches the production trainer and runs the candidate and baseline sequentially over the same multi-day stream (e.g., 3 days), comparing AUC at the end of the window. Because each run replays the full global stream through its own preprocessing workers, a single comparison takes days and substantial accelerator and preprocessing RAM.
\item \emph{Online live experiment:} trains a candidate through weeks of data to warm up and catch up to live traffic so weights and embeddings are fresh, then serves live traffic for days to weeks. Together, a full offline-to-online iteration takes weeks to months.
\end{itemize}

\textbf{Proxies for large models.} Hyperparameters can transfer from a small proxy model to a large one under a suitable parameterization~\cite{yang2022tensor}, but architecture and feature changes in recommenders often depend on model size. Our sandbox keeps the model and reduces the data instead.

\textbf{Reducing the data and regional isolation.} Data pruning selects informative examples~\cite{sorscher2022beyond}, and sampled evaluation metrics can disagree with full metrics~\cite{krichene2020sampled}. In online experimentation, graph cluster randomization~\cite{ugander2013graph,brennan2022cluster} and country-diverted designs~\cite{lin2024country} isolate network effects and preserve bipartite interaction density. We apply this regional-isolation principle to offline training data.

\textbf{LLM agents for ML.} LLM agents can implement and run ML experiments~\cite{lu2026towards,chan2025mlebench,wang2026selfevolving}, but they iterate only as fast as their evaluator allows. The Regional Sandbox provides a fast, cheap, and faithful evaluator for production recommenders.

\section{Regional Sandbox Design}
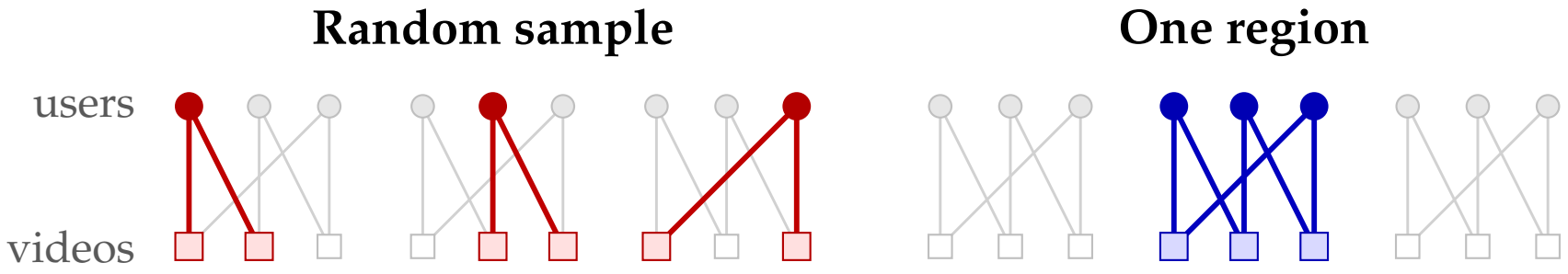
\begin{figure}[tb]
\centering
\begin{tikzpicture}[x=1.4cm,y=1.4cm,font=\small,
    uoff/.style={circle,draw=black!25,fill=black!10,inner sep=0pt,minimum size=4.6pt},
    voff/.style={rectangle,draw=black!25,fill=white,inner sep=0pt,minimum size=4.8pt},
    uon/.style={circle,draw=blue!70!black,fill=blue!70!black,inner sep=0pt,minimum size=5.4pt},
    von/.style={rectangle,draw=blue!70!black,fill=blue!15,inner sep=0pt,minimum size=5.6pt},
    uron/.style={circle,draw=red!70!black,fill=red!70!black,inner sep=0pt,minimum size=5.4pt},
    vron/.style={rectangle,draw=red!70!black,fill=red!12,inner sep=0pt,minimum size=5.6pt}]
  \foreach \idx/\shift/\panel in {0/0/Random sample,1/5.4/One region}{
    \begin{scope}[xshift=\shift cm]
      \node at (1.56,1.22) {\textbf{\panel}};
      \foreach \r/\ox in {0/0.0, 1/1.20, 2/2.40}{
        \foreach \k in {0,1,2}{
          \pgfmathsetmacro{\xp}{\ox + \k*0.36}
          \coordinate (u\r\k) at (\xp,0.84);
          \coordinate (v\r\k) at (\xp,0.12);
        }
        \foreach \a/\b in {0/0,0/1,1/1,1/2,2/0,2/2}{
          \draw[black!18,line width=0.55pt] (u\r\a)--(v\r\b);
        }
      }
      \ifnum\idx=0
        \foreach \r/\a/\b in {0/0/0,0/0/1, 1/1/1,1/1/2, 2/2/0,2/2/2}{
          \draw[red!75!black,line width=1.1pt] (u\r\a)--(v\r\b);
        }
        \foreach \r in {0,1,2}{\foreach \k in {0,1,2}{
          \node[uoff] at (u\r\k) {}; \node[voff] at (v\r\k) {};
        }}
        \foreach \r/\k in {0/0,1/1,2/2}{\node[uron] at (u\r\k) {};}
        \foreach \r/\k in {0/0,0/1,1/1,1/2,2/0,2/2}{\node[vron] at (v\r\k) {};}
        \node[font=\footnotesize,black!65,anchor=east] at (-0.18,0.84) {users};
        \node[font=\footnotesize,black!65,anchor=east] at (-0.18,0.12) {videos};
      \else
        \foreach \a/\b in {0/0,0/1,1/1,1/2,2/0,2/2}{
          \draw[blue!75!black,line width=1.1pt] (u1\a)--(v1\b);
        }
        \foreach \r in {0,1,2}{\foreach \k in {0,1,2}{
          \node[uoff] at (u\r\k) {}; \node[voff] at (v\r\k) {};
        }}
        \foreach \k in {0,1,2}{
          \node[uon] at (u1\k) {}; \node[von] at (v1\k) {};
        }
      \fi
    \end{scope}}
\end{tikzpicture}
\caption{Random vs.\ regional sampling on the same user--video graph (gray: full graph; colored: 3 users, 6 watches).}\label{fig:subgraph}
\end{figure}

\textbf{Why a region?} A watch connects a user to a video. Two datasets with the same number of watches can preserve very different relationships (Figure~\ref{fig:subgraph}). In the random sample, the watches are spread across the catalog: a user still has a watch history, but a video may have only one viewer in the sample. In a self-contained region, users tend to watch local videos, and those videos retain many of their other viewers. The model can learn both which videos a user watches and which users watch the same video. As we show in \S\ref{sec:quality} and \S\ref{sec:transfer}, this lets the regional model match production quality on regional traffic with lower run-to-run noise.

\textbf{Choice of region.} We need a region that is small and self-contained. We use one that holds about 4\% of the total data and has little cross-region consumption.

\textbf{Model.} The sandbox keeps the production architecture, training pipeline, and features, so any change validated in the sandbox applies directly to production.

\textbf{Online and offline modes.} Mirroring the two production stages (\S\ref{sec:bg}), the sandbox has two training modes:
\begin{itemize}
\item \emph{Online (streaming) mode:} trains continuously on the regional data stream like the production trainer, keeping models fresh for live A/B experiments.
\item \emph{Offline (materialized) mode:} since one region's data is small, a separate job pre-parses and materializes the region's training data to disk once, and every offline run reads directly from disk (\S\ref{sec:speed}), avoiding repeated log parsing and enabling much faster comparisons on a fixed snapshot.
\end{itemize}

\textbf{Training hyperparameters.} With 25$\times$ less data, hyperparameters must be adapted (Table~\ref{tab:mods}): keeping the batch size takes 25$\times$ fewer daily steps, and raising the learning rate by 4$\times$ improves AUC by about 0.5\%.

\begin{table}[tbp]
\centering
\caption{Configuration differences: production vs.\ Regional Sandbox.}\label{tab:mods}
\setlength{\tabcolsep}{12pt}
\begin{tabular}{lll}
\toprule
 & Production & Regional Sandbox \\
\midrule
Training data & all regions & one region ($\sim$4\%) \\
Daily training steps & 1$\times$ & 0.04$\times$ (25$\times$ fewer) \\
Learning rate & 1$\times$ & 4$\times$ \\
\bottomrule
\end{tabular}
\end{table}

\section{Live A/B Experiment}\label{sec:quality}
We ran a live A/B experiment on the region's traffic with three models: production (all data), a Small Data Sandbox (an equal-size random subset of the data), and the Regional Sandbox. The Small Data Sandbox reduces satisfied user engagement (combining engagement with user-satisfaction signals~\cite{christakopoulou2021reward}) by about 5\% relative to production, a statistically significant loss. The Regional Sandbox is neutral, although it trains on about 4\% of the data; this avoids degrading user experience and makes it practical to iterate with many more live experiments cheaply on the region's traffic.

\section{Speed and Resources}\label{sec:speed}
\subsection{Speed}
Table~\ref{tab:cost} compares the two modes with the production trainer on the same 7 days of data. The online mode trains about 10$\times$ faster (hours instead of days); the offline mode trains about 90$\times$ faster (about an hour). This further speedup comes from removing system bottlenecks that dominate short streaming runs: in streaming mode, live log parsing, batch-streaming stalls, and periodic start-up overhead limit accelerator utilization; reading pre-parsed, materialized data directly on the accelerator hosts removes those overheads and keeps the accelerators near full utilization.

\subsection{Resources}
Table~\ref{tab:res} lists the resources of both modes. This is a trade-off: with about 25$\times$ less data, the sandbox could in principle train 25$\times$ faster on the same resources. We trade part of this speed for cost: the online mode runs on half the accelerator chips and a quarter of the data preprocessing RAM (\S\ref{sec:bg}), and still trains about 10$\times$ faster. The offline mode removes the CPU-based preprocessing workers altogether, reading the materialized snapshot directly on the accelerator hosts.

\begin{table}[htbp]
\centering
\caption{Training time on 7 days of data, relative to production (lower is faster).}\label{tab:cost}
\setlength{\tabcolsep}{14pt}
\begin{tabular}{lc}
\toprule
 & Time \\
\midrule
Production trainer & 1$\times$ (days) \\
Regional, online mode & $\sim$0.1$\times$ \\
Regional, offline mode & $\sim$0.01$\times$ \\
\bottomrule
\end{tabular}
\end{table}

\begin{table}[htbp]
\centering
\caption{Resources, relative to production.}\label{tab:res}
\setlength{\tabcolsep}{14pt}
\begin{tabular}{lrrr}
\toprule
 & & \multicolumn{2}{c}{Regional} \\
\cmidrule(lr){3-4}
 & Production & online & offline \\
\midrule
Accelerator chips & 1$\times$ & 0.5$\times$ & 0.5$\times$ \\
Data preprocessing RAM & 1$\times$ & 0.25$\times$ & none \\
\bottomrule
\end{tabular}
\end{table}

\section{Offline Faithfulness and Variance}\label{sec:transfer}
Can a short sandbox run tell which way a change will move the production model? We compare the Regional Sandbox with a Small Data Sandbox that trains the same model on a random 4\% of the data, using the same chips, steps, and learning-rate settings. The metric is the AUC of one of the model's main engagement-prediction tasks, in basis points (1 bps = 0.01\% absolute).

\subsection{Method}
\textbf{Setup.} Comparing a change against its baseline over a multi-day window (here 3 days) is standard practice for offline evaluation of streaming ranking models. We back-test all changes made to the production model in a fixed time window whose production run and baseline both completed the 3-day window: 29 changes to the architecture, optimizer, embeddings and learning rate. The baseline is always the production model at that time. Both sandboxes run over the same 3-day calendar window (in 25$\times$ fewer steps) with no per-change tuning, applying the same change (scaling learning-rate changes by the same relative factor).

\textbf{Metrics.} We evaluate each sandbox on two metrics:
\begin{itemize}
\item \emph{Faithfulness:} whether a change that improves (or hurts) production moves in the same direction in the sandbox, comparing the sign of $\Delta$AUC (change minus baseline over the final 12 hours).
\item \emph{A/A variance:} how much AUC varies across six repeated runs of the same sandbox baseline, measured across four different 3-day start dates.
\end{itemize}

\subsection{Results}
\textbf{Lower A/A variance.} The Regional Sandbox has lower run-to-run noise in all four windows (Table~\ref{tab:noise}), and about 40\% lower noise overall (0.95 vs.\ 1.60 bps). Lower noise lets the sandbox detect smaller effects for the same run budget.

\begin{table}[tbp]
\centering
\caption{A/A run-to-run noise (standard deviation in bps AUC; lower is better; six runs per window).}\label{tab:noise}
\setlength{\tabcolsep}{14pt}
\begin{tabular}{lrr}
\toprule
3-day window & Regional & Small Data \\
\midrule
1 & 0.26 & 1.16 \\
2 & 0.79 & 0.81 \\
3 & 0.41 & 1.98 \\
4 & 1.66 & 2.07 \\
\midrule
Pooled (24 runs each) & \textbf{0.95} & 1.60 \\
\bottomrule
\end{tabular}
\end{table}

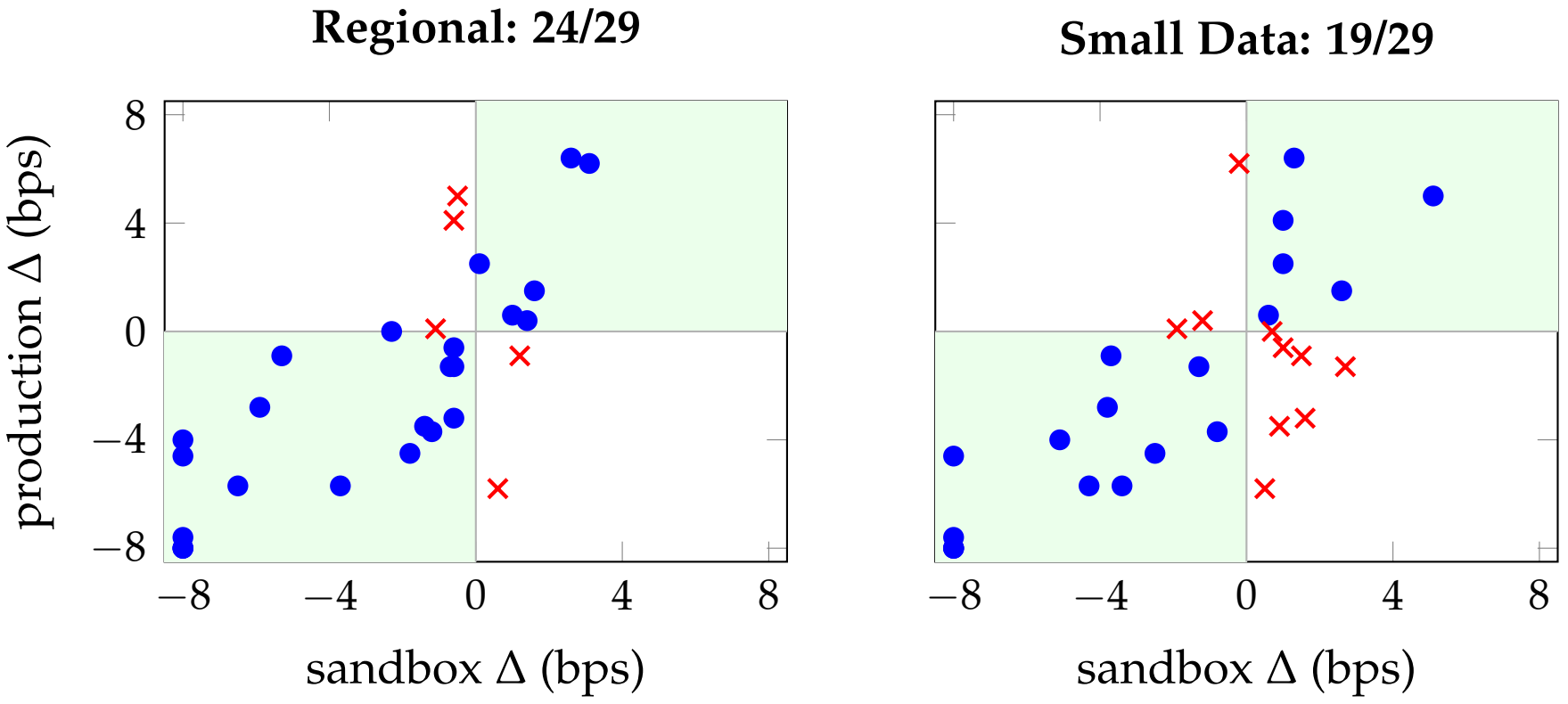
\begin{figure}[tbp]
\centering
\begin{tikzpicture}
\begin{groupplot}[group style={group size=2 by 1, horizontal sep=1.1cm, y descriptions at=edge left},
  width=6.2cm, height=5.0cm, xmin=-8.5, xmax=8.5, ymin=-8.5, ymax=8.5,
  xtick={-8,-4,0,4,8}, ytick={-8,-4,0,4,8}, tick label style={font=\footnotesize}, label style={font=\small}, title style={font=\small\bfseries},
  xlabel={sandbox $\Delta$ (bps)}]
\nextgroupplot[title={Regional: 24/29}, ylabel={production $\Delta$ (bps)}]
\fill[green!8] (axis cs:-8.5,-8.5) rectangle (axis cs:0,0); \fill[green!8] (axis cs:0,0) rectangle (axis cs:8.5,8.5);
\draw[gray!60] (axis cs:-8.5,0) -- (axis cs:8.5,0); \draw[gray!60] (axis cs:0,-8.5) -- (axis cs:0,8.5);
\addplot[only marks, mark=*, mark size=2.0pt, blue] coordinates {(-8.0,-8.0) (-8.0,-8.0) (-8.0,-8.0) (-8.0,-7.6) (-3.7,-5.7) (-6.5,-5.7) (-8.0,-4.6) (-1.8,-4.5) (-8.0,-4.0) (-1.2,-3.7) (-1.4,-3.5) (-0.6,-3.2) (-5.9,-2.8) (-0.6,-1.3) (-0.7,-1.3) (-5.3,-0.9) (-0.6,-0.6) (-2.3,-0.0) (1.4,0.4) (1.0,0.6) (1.6,1.5) (0.1,2.5) (3.1,6.2) (2.6,6.4)};
\addplot[only marks, mark=x, mark size=2.8pt, red, thick] coordinates {(0.6,-5.8) (1.2,-0.9) (-1.1,0.1) (-0.6,4.1) (-0.5,5.0)};
\nextgroupplot[title={Small Data: 19/29}]
\fill[green!8] (axis cs:-8.5,-8.5) rectangle (axis cs:0,0); \fill[green!8] (axis cs:0,0) rectangle (axis cs:8.5,8.5);
\draw[gray!60] (axis cs:-8.5,0) -- (axis cs:8.5,0); \draw[gray!60] (axis cs:0,-8.5) -- (axis cs:0,8.5);
\addplot[only marks, mark=*, mark size=2.0pt, blue] coordinates {(-8.0,-8.0) (-8.0,-8.0) (-8.0,-8.0) (-8.0,-7.6) (-4.3,-5.7) (-3.4,-5.7) (-8.0,-4.6) (-2.5,-4.5) (-5.1,-4.0) (-0.8,-3.7) (-3.8,-2.8) (-1.3,-1.3) (-3.7,-0.9) (0.6,0.6) (2.6,1.5) (1.0,2.5) (1.0,4.1) (5.1,5.0) (1.3,6.4)};
\addplot[only marks, mark=x, mark size=2.8pt, red, thick] coordinates {(0.5,-5.8) (0.9,-3.5) (1.6,-3.2) (2.7,-1.3) (1.5,-0.9) (1.0,-0.6) (0.7,-0.0) (-1.9,0.1) (-1.2,0.4) (-0.2,6.2)};
\end{groupplot}
\end{tikzpicture}
\caption{Sandbox vs.\ production $\Delta$AUC across 29 changes (blue: same sign; red: opposite; clipped at $\pm$8 bps).}\label{fig:scatter}
\end{figure}

\textbf{Higher faithfulness.} On the same data dates, the Regional Sandbox matches the production direction on 24 of 29 changes (83\%), compared to 19 of 29 (66\%) for the Small Data Sandbox (Figure~\ref{fig:scatter}). Both reliably catch large effects ($>$3 bps: 14/17 vs.\ 13/17). The gain is on smaller changes ($<$3 bps), where mature production models typically iterate: the Regional Sandbox stays accurate (10/12) while the noisier Small Data Sandbox drops to chance (6/12).

\section{Multi-Evaluator Agent}\label{sec:framework}
Given a user prompt $P$---either open-ended (e.g., improve AUC) or targeted (e.g., improve the optimizer, or cut 10\% of dense parameters at equal AUC)---and a compute budget $B$ (e.g., available accelerator chips), we propose a multi-evaluator agent framework (Algorithm~\ref{alg:use}) that operates over a set of evaluators spanning different scales and cost--fidelity trade-offs (e.g., sandboxes of different sizes alongside full-size trainers, in offline or online mode). In our setup, the agent uses four evaluators: (\texttt{sandbox}, \texttt{offline}), (\texttt{sandbox}, \texttt{online}), (\texttt{full-size}, \texttt{offline}), and (\texttt{full-size}, \texttt{online}). Every $\Delta t$, the agent wakes up, updates a shared journal with the progress of all active and finished runs across evaluators, and plans which runs to stop and how many new (\texttt{idea}, \texttt{evaluator}) experiments to launch asynchronously within $B$.

\begin{algorithm}[tbp]
\small
\caption{Multi-evaluator agent with a shared journal}\label{alg:use}
\begin{tabular}{@{}r@{\hspace{10pt}}p{0.93\linewidth}@{}}
 & \textbf{Input:} prompt $P$, interval $\Delta t$, compute budget $B$, LLM \texttt{agent} \\
1 & \texttt{journal = []} \hfill {\color{black!55}\textit{// shared across all evaluators}} \\
2 & \textbf{every} $\Delta t$: \\
3 & \quad \texttt{journal.update(exp\_status())} \hfill {\color{black!55}\textit{// active \& finished runs}} \\
4 & \quad \texttt{stops, launches = agent.plan(P, journal, B)} \\
5 & \quad \textbf{for} \texttt{exp} \textbf{in} \texttt{stops}: \\
6 & \quad\quad \texttt{stop(exp)} \hfill {\color{black!55}\textit{// e.g., unpromising runs}} \\
7 & \quad \textbf{for} \texttt{(idea, evaluator)} \textbf{in} \texttt{launches}: \\
8 & \quad\quad \texttt{launch\_async(idea, evaluator)} \\
\end{tabular}
\end{algorithm}

The shared journal records what changed, which baseline it was compared with, and the partial progress and final outcome of every run across all evaluators. Keeping feedback from all evaluators in one journal is key: cheap sandbox runs explore broadly and surface promising candidates, while higher-cost evaluators verify transfer and teach the agent which directions generalize rather than overfit to a cheaper proxy. For example, when iterating on a model change (\S\ref{sec:cases}), the agent screens variants in the offline sandbox and promotes top candidates to the full-size trainer or a live experiment; crucially, if a direction improves sandbox AUC but fails to transfer, logging that outcome in the shared journal steers subsequent sandbox exploration away from it.

Algorithm~\ref{alg:use} is intentionally kept high-level: our focus here is the evaluation environment and multi-evaluator loop rather than a specific agent design. In practice, \texttt{agent.plan} can evolve and combine promising solutions from past runs and encourage diversity across active and finished runs to avoid redundant experiments. All three sandbox properties enable this loop: \emph{speed} allows multiple iterations per day, \emph{low cost} allows exploring many ideas in parallel within $B$, and \emph{faithfulness} ensures that promoted candidates transfer to production.

\section{Case Studies}\label{sec:cases}
Engineers working with the LLM agent ran many experiments in the Regional Sandbox. Below are example findings verified in the production trainer, several of which have since been adopted in production.

\textbf{Hyperparameters and schedules.} Sweeps of the warm-up length, the optimizer momentum ($\beta_1$) and the shape of the learning-rate schedule, each against baseline runs, gave production gains of up to $+0.1$\% AUC.

\textbf{Embeddings.} Varying vocabulary size, embedding width, hashing, and sparse-optimizer settings showed that a larger vocabulary with wider embeddings gives up to $+0.08$\% production AUC.

\textbf{Architecture.} We used the sandbox to iterate on a new backbone that improves training throughput by nearly 19\% with $+0.04$\% production AUC. A second study searched for the best AUC with at most 90\% of the baseline's dense parameters; the winner cuts nearly 10\% of dense parameters at equal AUC.

\section{Limitations and Future Work}
We evaluate one ranking model and one hand-picked region, and sandbox live experiments are confined to that region's traffic. Automatically partitioning the user--video graph into multiple dense, self-contained clusters~\cite{backstrom2011network} is a natural next step: it avoids relying on a single geographic region and enables multiple independent sandboxes in parallel on separate traffic slices, raising throughput and coverage.

\section{Conclusion}
A Regional Sandbox trains the unchanged production architecture on one self-contained region. Evaluated on a major short-form video platform, it matches production quality in a regional live experiment (about 5\% ahead of equal-size random subsampling on satisfied user engagement) while training about 10$\times$ faster in online mode and 90$\times$ faster in offline mode on half the accelerator chips. Its offline signal has 40\% lower run-to-run noise and higher directional agreement with production (24 vs.\ 19 of 29 changes). Paired with our multi-evaluator agent framework, it enables fast, production-verified iteration for engineers and LLM agents.

\bibliographystyle{plainnat}
\bibliography{refs}

\end{document}